\documentclass[aps,prd,twocolumn,superscriptaddress,floatfix,nofootinbib]{revtex4-2}

\usepackage{graphicx}
\usepackage{amsmath}
\usepackage{amssymb}
\usepackage{bm}
\usepackage{xcolor}
\usepackage{dcolumn}
\usepackage{lineno}
\usepackage[colorlinks=true,allcolors=blue]{hyperref}

\newcommand{\Msol}{\,\mathrm{M}_\odot}

\newcommand{\Mbh}{M_{\rm BH}}
\newcommand{\Mstar}{M_{\star}}

\providecommand{\apj}{Astrophys. J.}
\providecommand{\apjl}{Astrophys. J. Lett.}

\providecommand{\mnras}{Mon. Not. R. Astron. Soc.}
\providecommand{\aap}{Astron. Astrophys.}
\providecommand{\araa}{Annu. Rev. Astron. Astrophys.}
\providecommand{\nat}{Nature}

\providecommand{\prd}{Phys. Rev. D}

\begin{document}

\title{Weighing Black Holes in Little Red Dots with LISA}

\author{Marta Volonteri}
\email{martav@iap.fr}
\affiliation{Institut d'Astrophysique de Paris, Sorbonne Universit\'e, CNRS, UMR 7095, 98 bis bd Arago, 75014 Paris, France}

\author{Rosalba Perna}
\email{rosalba.perna@stonybrook.edu}
\affiliation{Department of Physics and Astronomy, Stony Brook University, Stony Brook, NY 11794-3800, USA}

\author{Kienan Latzke-Cuadra}
\email{kienan.latzkecuadra@unige.ch}
\affiliation{Department of Astronomy, University of Geneva, Chemin d'Ecogia, CH-1290 Versoix, Switzerland}

\author{Melanie Habouzit}
\email{melanie.habouzit@unige.ch}
\affiliation{Department of Astronomy, University of Geneva, Chemin d'Ecogia, CH-1290 Versoix, Switzerland}

\author{Maxime Trebitsch}
\email{maxime.trebitsch@obspm.fr}
\affiliation{LUX, Observatoire de Paris, Universit\'e PSL, Sorbonne Universit\'e, CNRS, 75014 Paris, France}

\date{\today}

\begin{abstract}
The James Webb Space Telescope has uncovered a large population of compact,
red, high-redshift sources, the ``Little Red Dots'' (LRDs), whose spectra
suggest that many host accreting massive black holes (MBHs). The masses of
these MBHs remain highly uncertain: virial estimates from broad Balmer lines
place them at $10^{6}$--$10^{8}\Msol$, often well above the local
$\Mbh$--$\Mstar$ relation, whereas recent interpretations invoking electron
scattering or dense gaseous envelopes suggest masses lower by up to two orders
of magnitude. Because LRDs are abundant and their MBH masses straddle the
sensitivity window of the Laser Interferometer Space Antenna (LISA), their
mergers are potential gravitational-wave sources.
We compute the cosmological merger rate of MBHs and estimate the rate of events detectable by LISA under three assumptions for the MBH masses:
a population following the standard local MBH --stellar-mass relation,  an intrinsically overmassive population, and a light population with a  MBH mass of $\sim 10^4\Msol$.
 We find that the relative rates, together with the distributions of masses of high-redshift detected events, can help discriminate among the scenarios, even for populations producing indistinguishable luminosity functions. We also show that the AGN/LRD fraction, coupled with their luminosity functions already provide constraints on the combination of MBH masses and accretion rates.

\end{abstract}

\maketitle

\section{Introduction} \label{sec:intro}

One of the most surprising results of the first years of the \textit{James
Webb Space Telescope} (JWST) has been the discovery of a numerous population
of compact, red sources at $z\sim4$--$9$, dubbed ``Little Red Dots''
(LRDs; see, e.g., Refs.~\cite{Labbe2023,Matthee2024,Greene2024,Kocevski2025,Kokorev2024}).
LRDs are characterized by a distinctive ``V-shaped'' spectral energy
distribution, with a blue rest-frame ultraviolet continuum and a steep, red
rest-frame optical continuum, the inflection occurring close to the Balmer
limit \cite{Setton2024}. They are spatially unresolved or very compact, with
effective radii of $\lesssim 100$--$200$\,pc, and their comoving number
densities, $\sim10^{-5}$--$10^{-4}$\,cMpc$^{-3}$, exceed by up to two orders
of magnitude those expected from the extrapolation of the UV-selected quasar
luminosity function \cite{Greene2024,Kocevski2025,Greene2026}. Spectroscopic follow-up
has revealed broad Balmer emission lines, with widths of
$\sim10^{3}$--$4\times10^{3}$\,km\,s$^{-1}$, in a large fraction of them
\cite{Greene2024,Matthee2024}. At the same time, LRDs show several properties
that are unusual for active galactic nuclei (AGN): they are extremely weak in
X-rays, even in stacks \cite{Ananna2024,Yue2024,Maiolino2025}, faint in the radio \cite{Mazzolari2026}, and generally lack the hot-dust emission expected from a dusty torus (see, however, the LRD sample presented by \citet{Delvecchio2025}, which displays evidence of host dust). In several objects, the
spectra display Balmer absorption lines and Balmer breaks stronger than can be
produced by evolved stellar populations
\cite{InayoshiMaiolino2025,Naidu2026,deGraaff2025}.

The physical nature of LRDs is still debated. A first class of models
interprets them as compact, massive star-forming galaxies, in which the red
optical continuum is produced by evolved or dusty stellar populations
(e.g., Refs.~\cite{Labbe2023,PerezGonzalez2024,Baggen2024}). Purely stellar models,
however, struggle to explain the broad Balmer lines and imply extreme stellar
densities. A second class identifies LRDs with accreting MBHs, either as
dust-reddened AGN embedded in a host galaxy
(e.g., Refs.~\cite{Greene2024,Kocevski2025,MadauMaiolino2026}), or, more recently, as MBHs enshrouded
in dense, nearly dust-free gaseous envelopes that produce the Balmer break and
absorption features and suppress the X-ray emission
\cite{InayoshiMaiolino2025,Naidu2026,deGraaff2025,Kido2025,Liu2025}. Related
scenarios interpret LRDs as quasi-stars, i.e., MBHs accreting at highly
super-Eddington rates inside massive, radiation-supported envelopes
\cite{BegelmanDexter2026,Gentile2026,Santarelli2026,Cantiello2026,Curtis2026,Hassan2026}.

In this work, we focus on the second class of models, in which LRDs host an
MBH. Even within this class, the MBH masses are uncertain by up to two orders
of magnitude. Single-epoch virial estimates based on the broad Balmer lines
yield $\Mbh\sim10^{6}$--$10^{8}\Msol$, implying MBHs that are overmassive by
factors of $\sim10$--$100$ relative to the local $\Mbh$--$\Mstar$ relation
(e.g., Refs.~\cite{Harikane2023,Maiolino2024,Pacucci2023}). However, these estimates
are based on scaling relations whose applicability to LRDs is
unclear. If the line widths are dominated by electron scattering in a dense
ionized medium, the intrinsic line cores are much narrower and the inferred
masses drop to $\Mbh\sim10^{5}$--$10^{7}\Msol$ \cite{Rusakov2026}, an
interpretation that is itself debated. Upper limits from X-ray
non-detections, assuming Eddington-limited accretion, also favor lower masses
\cite{Ananna2024}, although LRDs may be intrinsically X-ray weak. Dense-gas
envelope and quasi-star models naturally accommodate a range of masses, with
late-stage quasi-stars expected to host MBHs of $\gtrsim10^{6}\Msol$
\cite{BegelmanDexter2026}. Direct dynamical constraints exist only for a
handful of objects \cite{Juodzbalis2026}. The MBH mass scale of LRDs is
therefore one of the key open questions for understanding their nature and
their role in MBH growth.

Gravitational waves (GWs) offer an independent probe of this mass scale. LISA will detect the coalescence of MBHs with
masses of $\sim10^{4}$--$10^{7}\Msol$ up to $z\gtrsim10$ with a high
signal-to-noise ratio \cite{AmaroSeoane2023,Colpi2024}, a range that
coincides with the masses proposed for LRDs. GWs directly measure the detector-frame MBH masses with exquisite accuracy and the source-frame masses at a percent level, with the main uncertainty coming from the determination of the luminosity distance. Because LRDs are abundant at
$z\sim4$--$8$, mergers of their host galaxies, and eventually of their MBHs,
may contribute significantly to the LISA event rate. Crucially, both the number
of detectable events and their distribution in mass and redshift depend on the
assumed MBH masses: lighter MBHs merge at higher frequencies, closer to the
sweet spot of LISA, but produce weaker signals, whereas heavier MBHs produce
louder signals at lower frequencies, where the sensitivity of LISA degrades.

In this Letter we compute the merger rate of MBHs in AGN/LRDs under three
different assumptions for their masses, and for each scenario we estimate the
rate of mergers detectable by LISA. We show that the relative rates, together
with the mass and redshift distributions of the detected events, can help
discriminate among the models. The paper is organized as follows: in
Sec.~\ref{sec:methods} we describe the cosmological merger rate and the MBH
mass models; in Sec.~\ref{sec:results} we present the predicted LISA rates;
and in Sec.~\ref{sec:conclusions} we summarize  our results.

\section{Methods} \label{sec:methods}

\subsection{Global merger rates}

We compute the cosmological merger rate of MBH hosts using the
\textsc{Obelisk} simulation \cite{Trebitsch2021}, a zoomed cosmological
radiation-hydrodynamics simulation down to $z=3.5$ that follows the formation of galaxies and
MBHs, including MBH seeding, accretion, feedback and dynamics, in a region of about $10^4$~Mpc$^3$ (comoving), representing an overdensity. Note that, by being an overdensity, its galaxy mass function extends to larger masses compared to an average volume and it allows us to probe a broader galaxy mass range. On the other hand, however, the galaxy number density is higher than in an average volume. We discuss below how we account for this bias.

\textsc{Obelisk} has a spatial resolution of 35~pc (proper), a stellar mass resolution of $10^4 \Msol$ and a dark matter resolution of $\sim 10^6 \Msol$ in the zoomed region. Galaxies and halos are identified as overdensities composed of more than 100 collisionless particles (stars and dark matter) \cite{Tweed2009,Aubert2004,Trebitsch2021}.

We construct the parental links across snapshots for both halos and subhalos using the TreeMaker code \cite{Tweed2009} adapted to read the \textsc{Obelisk} halo data catalogs, and retain additional dark matter and stellar properties. Each particle in the simulation is attributed a unique identifier, which can be used to follow the particle's membership through consecutive snapshots. The progenitor-descendant connection is determined by overlapping identifiers in each one's member particles. The descendant receiving the largest fraction of the progenitor's dark matter mass is considered as the main branch. When multiple progenitors point to the same main descendant, we consider that the (sub)halos have merged. This process, repeated across all snapshots, establishes the parental links used to follow a halo or subhalo throughout the simulation.

We only keep mergers with mass ratio $>0.05$, since very minor mergers are expected to be subject to tidal stripping, causing the MBHs to remain wandering. We optimistically assume that all galaxy mergers lead to an MBH merger and do not include dynamical delays between galaxy and MBH mergers.

Because the simulated volume is not representative of the average Universe,
we rescale the normalization of the merger rate following
\citet[][Sec.~2.3]{Volonteri2025}. This gives us a lower limit on the merger rate, as high-$z$ progenitors of protoclusters (such as the Obelisk region) fill a relatively large fraction of the cosmic volume, and a large fraction of massive galaxies reside in these overdensities \cite{Chiang2017}.
We first rescale the galaxy mass function in \textsc{Obelisk} to match, in bins of mass and redshift, the galaxy mass function in \textsc{NewHorizon}, a simulation with the same resolution and physics, but of an average region. We then compute the galaxy merger rate for the mass range common between the two simulations ($6.5<\log(M_{\rm gal}/\Msol)<8$), and we find that, even rescaling the number density of galaxies, the merger rate in \textsc{Obelisk} remains higher by a factor of two. This is caused by galaxy mergers being more common in a biased region. We therefore rescale the merger rate by an additional factor of two to obtain the same number of mergers per unit volume and time in \textsc{Obelisk} and \textsc{NewHorizon}.

\begin{figure}
    \centering
    \includegraphics[width=\linewidth]{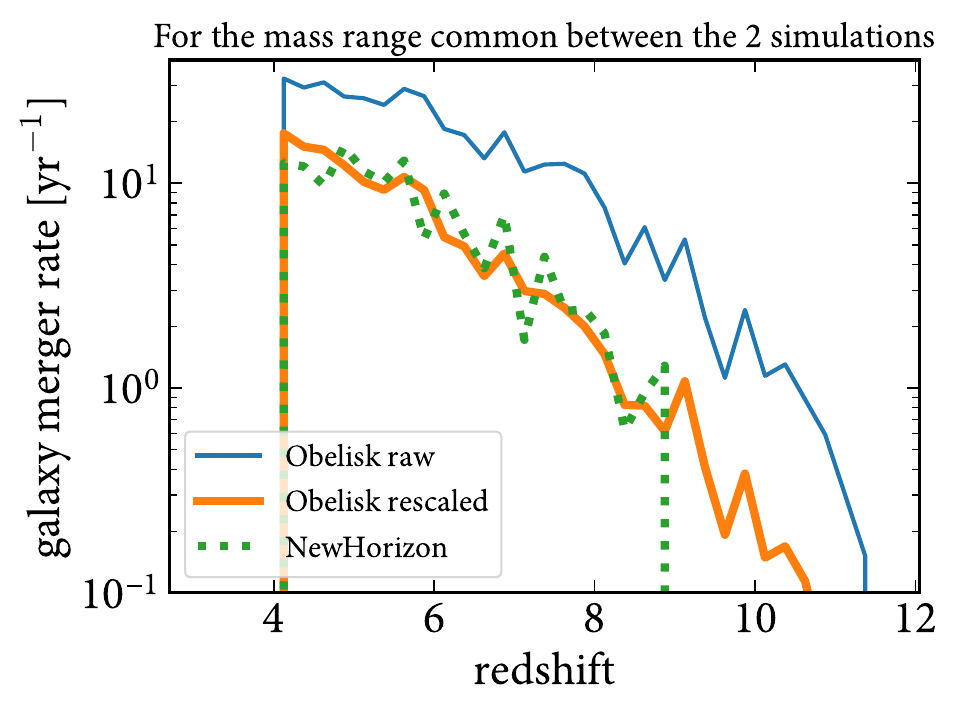}
    \caption{Comparison between the galaxy merger rate from the \textsc{Obelisk} simulation (raw data in blue, thin curve) and the rescaled
    model (in orange, thick curve), which matches the rate from the \textsc{NewHorizon} simulation (green dotted line) over the redshift interval where data are available.}
    \label{fig:galmergers}
\end{figure}

The number of mergers per unit time in the observer's frame is obtained by integrating the
comoving merger rate density over redshift,
\begin{equation}
\frac{{\rm d}N}{{\rm d}t_{\rm obs}} = \int
\frac{{\rm d}{n}}{{\rm d}z}\,\left|\frac{{\rm d}z}{{\rm d}t}\right|
\frac{1}{1+z}\,\frac{{\rm d}V_{\rm c}}{{\rm d}z}\,{\rm d}z ,
\label{eq:rate}
\end{equation}
where ${n}(z)$ is the comoving merger
density, ${\rm d}V_{\rm c}/{\rm d}z$ is the comoving volume element,
and ${\rm d}t/{\rm d}z = -[(1+z)H(z)]^{-1}$, with $H(z)$ being the Hubble parameter.

Figure~\ref{fig:galmergers} shows the galaxy merger rate as a function of
redshift. The raw \textsc{Obelisk} rate exceeds the rescaled one by a factor
of $\sim4$--$5$ at all redshifts where both are available, as expected for a
simulation that targets an overdense region. After rescaling, the merger rate
peaks at $z\sim4$ and declines steadily towards high redshift, by about one
order of magnitude by $z\sim7$ and by three orders of magnitude by
$z\sim11$--$12$. The rescaled rate agrees well with that of the
\textsc{NewHorizon} simulation (green curve) over the redshift range
covered by both, $3.5\lesssim z\lesssim7.5$, which supports our
normalization.

\subsection{MBH mass models}

We assign MBHs to the merging galaxies according to three models, chosen to
bracket the range of masses discussed in Sec.~\ref{sec:intro}:
\begin{itemize}
\item \textit{Local model:}
MBH masses are tied to the stellar component of the galaxy mass, $M_{\rm gal}$,
calibrated in the local Universe, that is $\Mbh=10^{-3}M_{\rm gal}$,
representing the lower end of the proposed mass scale, as expected if the
virial estimates are biased high by large factors. We include a scatter of 0.5~dex, an intermediate value among those in the literature (between 0.3 and 0.8, depending on the sample and on how the uncertainty in stellar mass is treated \cite{Reines2015,Greene2020}).
\item \textit{Overmassive model:}
MBH masses are overmassive with respect to the stellar component of the galaxy mass
by a factor of 100 compared to the local Universe, yielding $\Mbh=0.1 M_{\rm gal}$. We include a scatter of 0.3~dex, to avoid producing overly massive MBHs.
\item \textit{Light model:}  MBHs have a mass $\Mbh=10^{4}\Msol$,
with a Gaussian scatter of 0.5 dex in $\log(\Mbh)$, a model that captures the hypotheses of LRDs as light quasi-stars. In this case we limit the model to low-mass galaxies ($M_{\rm gal}<10^9 \Msol$).
\end{itemize}

For each model, we assume that only a fraction of the MBHs manifest themselves as active MBHs, including LRDs. We refer to this fraction as the active fraction (AF), which can also be interpreted as the duty cycle. We further consider that MBHs may not be ubiquitous in galaxies, leading to an occupation fraction (OF), which is defined as the probability that a galaxy hosts an MBH. The AF only affects the luminous population, therefore it enters the luminosity function as a linear normalization factor. The OF affects both the luminosity function (linearly), and the merger rate (through the square, as both galaxies have to host an MBH to undergo a merger). The fraction of galaxies hosting an active AGN/LRD is given by the product of AF and OF. For simplicity, we assume that AF and OF are constant, rather than mass-dependent.

The choices for OF and AF are in the conservative range of what is found observationally when comparing LRDs with galaxies of similar stellar mass;
\citet{PerezGonzalez2024} found the LRD fraction to be $14\% \pm 3\%$ of
the global population of galaxies with similar redshifts and masses. On the other hand, \citet{Hainline2025} find that LRDs are about 30\% of broad-line AGN, which in turn are found in about 10-20\% of galaxies, therefore the exact LRD/AGN fraction is still under discussion. Selection effects may also be at play, therefore an AGN/LRD fraction between 0.01 and 0.1 seems reasonable to reproduce the luminosity function at the same time, as we show below.

When modeling the luminosity of active MBHs and LRDs, we consider a Gaussian distribution in $\log(f_{\rm Edd})$, centered on $f_{\rm Edd}=0.5$, with a width of 0.5 dex for the Local and Overmassive cases (motivated by Ref.~\cite{Volonteri2017}). This is because one of the leading explanations for LRDs is that they are super-Eddington AGN, and this distribution allows for a significant super-Eddington population. We cannot allow all MBHs to be super-Eddington, especially in the Overmassive case, because the luminosity function would be highly overestimated. This could be compensated with a much lower AF, but then the fraction of galaxies hosting LRDs would be too low to match the observations, as discussed above.

To mimic radiation trapping causing a logarithmic dependence of luminosity on accretion rate \citep{1982MitAG..57...27P}, we limit the actual luminosity to the Eddington value for the MBH in the Local and Overmassive cases. In the Light case, instead, we assume that the Gaussian distribution in $\log(f_{\rm Edd})$ is centered on $f_{\rm Edd}=25$ and we do not cap the luminosity. This is because in the quasi-star model accretion is Eddington-limited for the total quasi-star mass, but it is super-Eddington for the MBH. The distribution of luminosities in this case can be interpreted as a distribution of quasi-star masses. With the MBH mass fixed, this would correspond to different evolutionary stages for quasi-stars of different masses \cite{Coughlin2024,Santarelli2026,Hassan2026a,Hassan2026}.]

\subsection{LISA detectability}

For each merger, we compute the sky-, polarization- and inclination-averaged
signal-to-noise ratio (SNR) in LISA, using the non-spinning inspiral--merger--ringdown waveforms IMRPhenomA of Refs.~\cite{Ajith2007,Ajith2008} (we note that these waveforms have been calibrated for not too dissimilar mass ratios, and we extrapolate their validity) and the analytic sensitivity curve of Ref.~\cite{Babak2021}, including the confusion noise from Galactic white-dwarf binaries. We assume a mission duration of 4\,yr, with a merger time randomly extracted during the mission lifetime, and redshift the masses to the detector frame for the \textsc{Obelisk} cosmology (Flat $\Lambda$CDM $(H_0=70.4 \; {\rm km/s/Mpc}, \Omega_0=0.272)$). We consider an event detectable if its SNR exceeds 10. 

\section{Results} \label{sec:results}

\begin{figure}
    \centering
    \includegraphics[width=\linewidth]{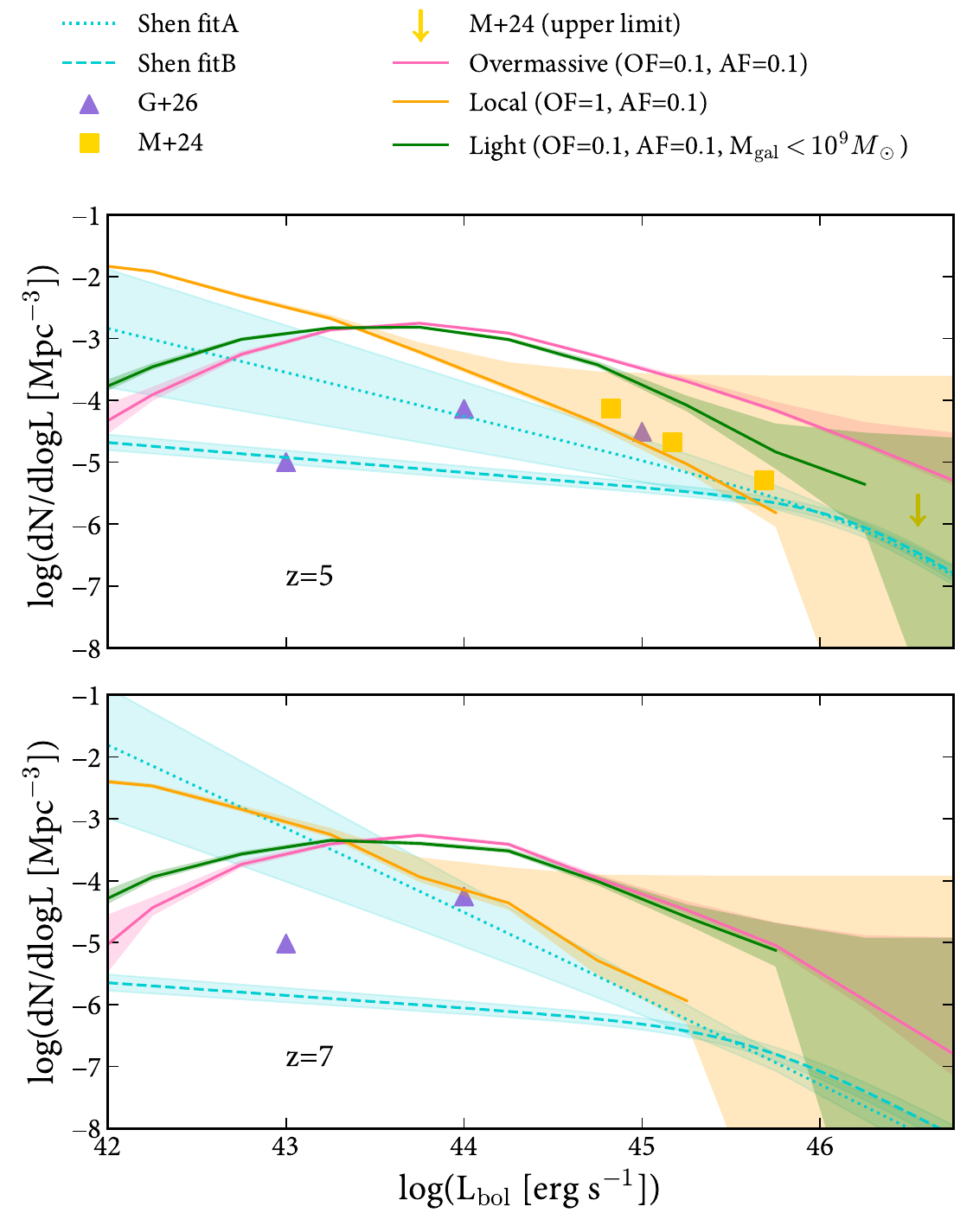}
    \caption{Predictions for the luminosity function for the three models, compared with the extrapolation of the quasar
    luminosity function of \citet{Shen2020} (fits A and B, labeled ``Shen fitA'' and ``Shen fitB''). The points show the observational results of \citet{Matthee2024} and \citet{Greene2026} (labeled M+24 and G+26, respectively).}
    \label{fig:LF}
\end{figure}

As a consistency check, Fig.~\ref{fig:LF} compares the bolometric luminosity
functions predicted by the three models at $z=5$ and $z=7$ with observational
estimates for AGN and LRDs \cite{Matthee2024,Greene2026} and with the
extrapolation of the quasar luminosity function
of \citet{Shen2020}, fits A and B. The shaded areas show the $1\sigma$ envelope given by the combination of errors in the fits of Ref.~\cite{Shen2020} (thus giving an upper limit to the error band), and the Poisson uncertainty on model counts, taking into account small-number statistics \cite{Gehrels1986}.

At both redshifts, the Local model reproduces the observed abundance of LRDs at $L_{\rm bol}\sim10^{44}$--$10^{45.5}\,{\rm erg\,s^{-1}}$ within a factor of a few, keeping in mind that the data at $z\sim 7$ are scant.
The Light and Overmassive models predict similar luminosity functions, which
exceed the observed abundances by $\sim0.5$--$1$\,dex at
$L_{\rm bol}\gtrsim10^{44}\,{\rm erg\,s^{-1}}$. We stress that this depends linearly on the product $\rm{AF}\times \rm {OF}$: we have chosen here AF$\,=0.1$ and OF$\,=0.1$ for both Light and Overmassive, but we would obtain the same result with AF$\,=0.01$ and OF$\,=1$.

\begin{figure}
    \centering
    \includegraphics[width=\linewidth]{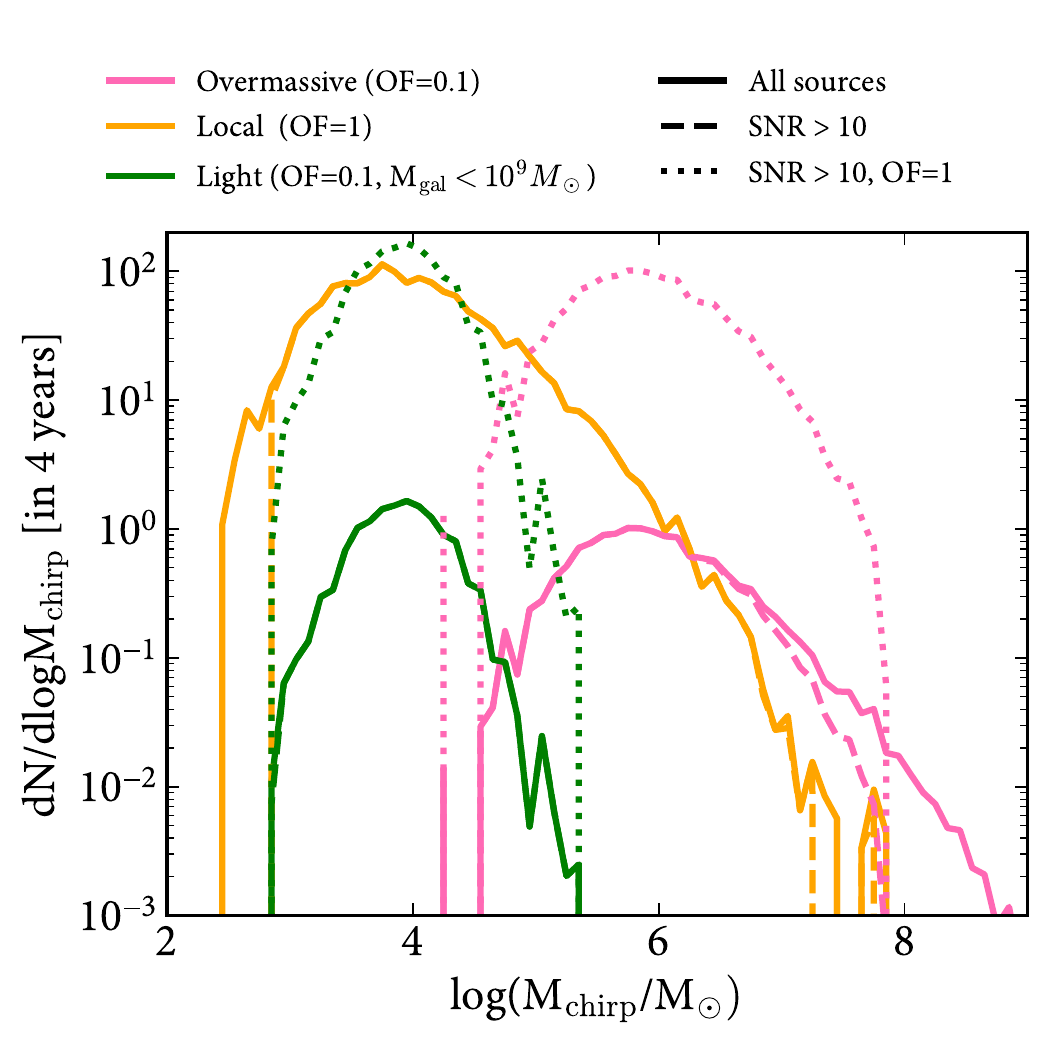}
    \caption{Distribution of the masses of the merging MBHs at $z>3.5$ as a function of the chirp mass in the source frame, showing the observable rate per year integrated over redshift. The full sample is shown with solid curves, the sources detected with SNR$\,>10$ with dashed curves. For the Light and Overmassive cases we show two curves: one for an occupation fraction of 10\% and one for an occupation fraction of 100\% (dotted curve; note that in this case the active fraction must then be 1\% instead of 10\% to obtain the same luminosity function).}
    \label{fig:MdistrmergingBH.pdf}
\end{figure}

\begin{figure*}
    \centering
    \includegraphics[width=\linewidth]{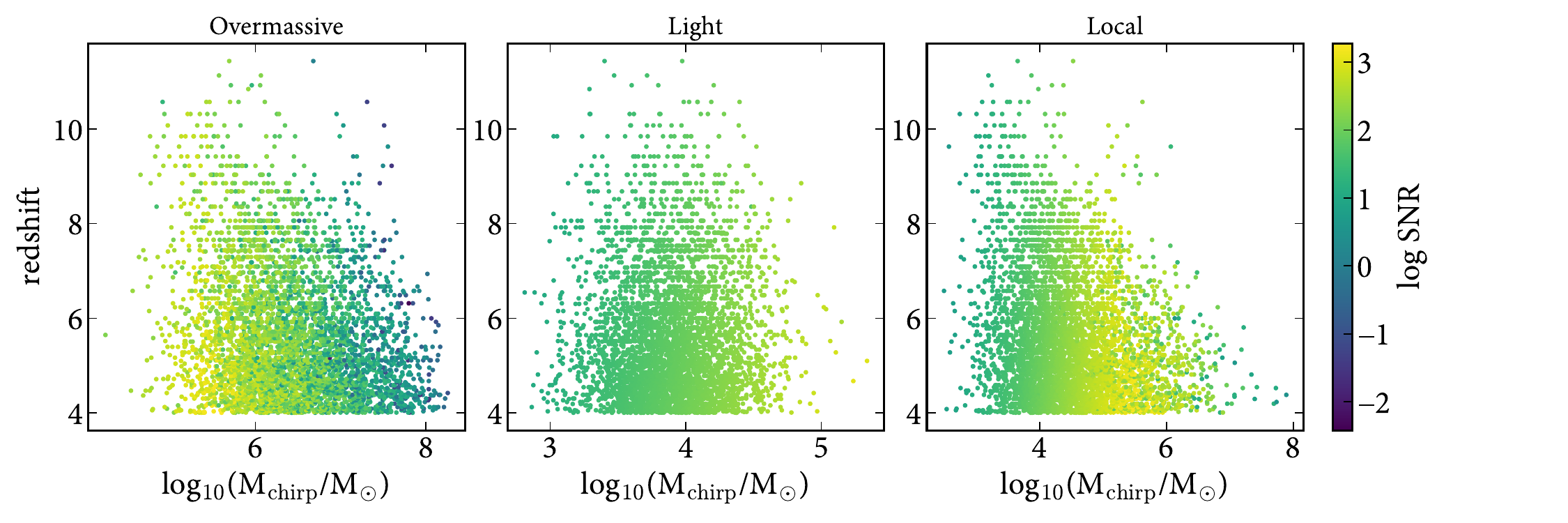}
    \caption{SNR of the GW signals of merging MBHs in LISA for the three models.}
    \label{fig:SNR}
\end{figure*}

A point worth noting is that the Light model, where we only include galaxies with $M_{\rm gal}<10^9 \Msol$, still produces numerous bright sources: this is because the number density of galaxies is dominated by low-mass galaxies. A small number of bright MBHs in low-mass galaxies overpowers the number of similar-brightness MBHs in high-mass galaxies. This would be true also for the Overmassive case: we would obtain an indistinguishable luminosity function if we limited the model to $M_{\rm gal}<10^9 \Msol$ as well. This is a manifestation of Lauer's bias \cite{Lauer2007}.

At the faint end,
$L_{\rm bol}\lesssim10^{43}\,{\rm erg\,s^{-1}}$, all models predict number
densities well above the current observational constraints, which are, however, possibly incomplete at low luminosities.

The distributions of chirp masses of the merging MBHs in the three models are
shown in Fig.~\ref{fig:MdistrmergingBH.pdf}. The three models populate
largely distinct, partially overlapping ranges of chirp mass. In the Light
model, the distribution is narrow and peaks at $\log(M_{\rm chirp}/\Msol)\simeq4$,
reflecting the assumed mass of $10^{4}\Msol$ and its 0.5\,dex scatter. In the
Local model, the distribution peaks at a similar chirp mass,
$\log(M_{\rm chirp}/\Msol)\sim3.5$--$4$, but has an extended tail towards high
masses, reaching $\log(M_{\rm chirp}/\Msol)\sim7$, which traces the mass
distribution of the host galaxies. In the Overmassive model, the distribution
is shifted by two orders of magnitude, peaking at
$\log(M_{\rm chirp}/\Msol)\sim5.5$--$6.5$ and extending up to
$\log(M_{\rm chirp}/\Msol)\sim9.5$.

The dashed lines in Fig.~\ref{fig:MdistrmergingBH.pdf} show the subset of
mergers detectable by LISA with SNR$\,>10$. In the Light and Local models, the detectable population closely follows the full distribution, with only the lowest-mass
systems lost, and a few high-mass systems in the Local case. In the Overmassive model, the most massive mergers, with
$\log(M_{\rm chirp}/\Msol)\gtrsim8$, are not detected, because they merge at
frequencies below the most sensitive band of LISA.

Figure~\ref{fig:SNR} shows the distribution of the merging MBHs in the
chirp mass--redshift plane, color-coded by their SNR in LISA. Mergers occur
over a broad range of redshifts, $3.5\lesssim z\lesssim15$, with the bulk at
$z\sim4$--$9$.

In the Light model, almost all mergers have ${\rm SNR}\gtrsim10$, and the SNR
increases with chirp mass, from ${\rm SNR}\sim10$ for
$\log(M_{\rm chirp}/\Msol)\sim3$ to ${\rm SNR}\sim10^{3}$ for
$\log(M_{\rm chirp}/\Msol)\sim5$, with a weaker dependence on redshift. MBHs of
$\sim10^{4}\Msol$ merge close to the frequencies at which LISA is most
sensitive, so that essentially every merger in this model is detectable out
to the highest redshifts probed.

In the Local and Overmassive models, the SNR spans a much wider range, from
${\rm SNR}\sim10^{-2}$ to $\gtrsim10^{2}$, and shows a large scatter both at fixed
chirp mass and fixed redshift. This scatter arises because, in these models, the MBH
masses are tied to the masses of the host galaxies, so that the mass ratios
of the merging MBHs follow those of the galaxy mergers, which are often
minor; at fixed chirp mass, unequal-mass binaries produce weaker signals.
In the Light model, instead, the masses of the two MBHs are drawn independently from the same distribution, so that the mass ratios are typically close to unity. In the Overmassive model, the SNR is highest for $\log(M_{\rm chirp}/\Msol)\sim5$--$7$ and decreases for
more massive systems, whose signals fall at the low-frequency end of the
LISA band. The result is the opposite for the Light and Local model, where the signals falling out of the LISA band are those of the lightest MBHs.

Integrating Eq.~(\ref{eq:rate}) over the detectable mergers, we predict
LISA rates of 137.4, 1.338 (133.8) and 1.38 (138.0) in 4 years for the Local, Overmassive and Light models, respectively, assuming for the latter two that 10\% (100\%) of galaxies host MBHs (for the Local model we only consider a 100\% OF in order not to underpredict the luminosity function).




The merger rate alone already provides constraints on the OF: a low merger rate is a signature of a small occupation fraction. Since the merger rate scales as $\rm{OF}^2$, it is very sensitive to this quantity. We recall that the population is dominated by MBHs in low-mass galaxies, where the OF is most uncertain, therefore this is an important probe. We note, however, that we have not modeled the dynamical evolution here, therefore a low merger rate could also be a symptom of the inability of MBHs to merge in high-$z$ galaxies. On the one hand, the decay time is shorter for more massive MBHs, so the Light and Local models are more optimistic than the Overmassive case. On the other hand, regarding LRDs specifically, their hosts are very compact, which is favorable to MBH mergers, as there is little ``room to wander'' in the supposedly deep potential wells. We have checked how the results depend on the minimum galaxy mass ratio considered for efficient mergers: for $q>0.1$ the merger rate decreases by a factor of $\sim 0.8$ and for $q>0.25$ by a factor of $\sim 0.5$. The chirp mass distribution of detected events maintains a similar shape. 

The chirp-mass distribution, in cases with a sufficiently high merger rate to be statistically significant, is instead a strong discriminant of the masses of MBHs in LRDs and AGN. A key result is that this distribution differs significantly even for models that are completely degenerate in terms of luminosity function. We stress again that, contrary to electromagnetic observations, GWs measure the MBH mass with high accuracy, provided that the luminosity distance does not have a large uncertainty, which is expected to be the case for high-SNR sources.

\section{Conclusions} \label{sec:conclusions}

We have estimated the rate of LISA-detectable mergers of MBHs hosted in AGN and LRDs, combining the merger rate from the \textsc{Obelisk} simulation, normalized to the observed LRD abundance, with three different assumptions for the MBH masses. We have taken a simple approach to modeling the MBH population; in particular, we have optimistically assumed that all galaxy mergers with mass ratio $>0.05$ lead to an MBH merger, and used empirically and physically motivated distributions for MBH mass scalings and Eddington rates. Our main results are:

\begin{itemize}

\item In order to reproduce at the same time the LRD fraction and the AGN luminosity function for overmassive MBHs, the fraction of super-Eddington accretors cannot be unity.

\item The luminosity function in the AGN/LRD range and the LISA MBH merger rate are mainly determined by MBHs hosted in low-mass galaxies ($M_{\rm gal}<10^6 \Msol$).

\item Populations that give similar AGN luminosity functions can be distinguished by the rate and mass distribution of merging MBHs in LISA.

\item The merger rate is mostly sensitive to the fraction of galaxies hosting MBHs, while the mass distribution is mostly sensitive to the mass of LRDs/AGN, providing an independent way of constraining or distinguishing models.

\end{itemize}

\begin{acknowledgments}
MV acknowledges funding from the French National Research Agency (grant ANR-21-CE31-0026, project MBH\_waves) and from the Centre National d'Etudes Spatiales (CNES).
RP acknowledges support by NASA grant 80NSSC25K7552. MV thanks Stas Babak for checking the code to calculate the LISA SNR. This work made use
of Anthropic's Claude and OpenAI's ChatGPT for assistance with
code development and debugging.
\end{acknowledgments}

\bibliographystyle{apsrev4-2}
\bibliography{biblio}

\end{document}